\documentclass[journal]{IEEEtran}

\usepackage{amsmath}
\usepackage{amssymb}
\usepackage{graphicx}
\usepackage{booktabs}
\usepackage{array}
\usepackage{multirow}
\usepackage{url}
\usepackage{tikz}
\usepackage{pgfplots}
\usepackage{pgfplotstable}
\usepackage{placeins}
\usepackage[hidelinks]{hyperref}
\usepackage[ruled,vlined,linesnumbered]{algorithm2e}
\usepackage{xcolor}
\usetikzlibrary{arrows.meta, positioning}
\usepackage{quantikz}
\usepackage[normalem]{ulem}

\title{
 Circuit-Specific Template Library Pruning for Quantum Circuit Optimization
}

\author{Ruiyang~Wang, Wenqi~Zhang, Xiangzhen~Zhou, Xin~Hong,
        Pengcheng~Zhu, Fanxu~Meng, and~Shenggang~Ying%
\thanks{\textit{(Corresponding authors: Xiangzhen~Zhou and Xin~Hong.)}}%
\thanks{Ruiyang Wang, Wenqi Zhang, and Xiangzhen Zhou are with Arclight Quantum
Computing Inc., Suzhou, Jiangsu, China (e-mail: \mbox{15666280393@163.com};
\mbox{zhangwenqi@hdu.edu.cn}; \mbox{zhouxiangz@qq.com}).
Wenqi Zhang is also with Hangzhou Dianzi University, China.
Xiangzhen Zhou is also with Nanjing Tech University, Nanjing, Jiangsu, China.}%
\thanks{Xin Hong and Shenggang Ying are with the Institute of Software, Chinese
Academy of Sciences, Beijing, China (e-mail: \mbox{hongxin@ios.ac.cn};
\mbox{yingsg@ios.ac.cn}).}%
\thanks{Pengcheng Zhu is with Taizhou University, Taizhou, Jiangsu, China
(e-mail: \mbox{zhupcnt@163.com}).}%
\thanks{Fanxu Meng is with Nanjing Tech University, Nanjing, Jiangsu, China
(e-mail: \mbox{mengfanxuchina@163.com}).}%
}

\begin{document}
\maketitle

\begin{abstract}
Template matching is an important method for quantum circuit optimization. Large template libraries provide more optimization opportunities for quantum circuits, yet they inflate the search cost of template matching. To balance template matching time and circuit optimization quality, we present a two-stage framework that prunes a full template library into circuit-specific sublibraries. In the first stage, we combine graph neural networks (GNNs) with multi-task learning to retrieve candidate templates. We rerank them using a cross-attention model trained with a pairwise ranking loss and retain a fixed number of top-ranked templates. In the second stage, a backend-specific kernel regression model adaptively determines how many templates to retain from this library based on five circuit features. To our knowledge, this is the first method to tailor the size of the template library for each individual circuit prior to the matching search. Evaluated on 26 circuits, our method reduces the template library size by more than 99\% on average while improving both gate optimization quality and runtime efficiency. The mean gate reduction of our method is 13.43×, 6.80×, 9.12×, and 5.15× relative to Quartz, QUESO, QCEL+Quartz, and QCEL+QUESO, respectively.
\end{abstract}

\begin{IEEEkeywords}
quantum circuit optimization, template matching, template library, pruning.
\end{IEEEkeywords}

\section{Introduction}
\label{sec:intro}

\IEEEPARstart{Q}{uantum} circuit optimization is a critical step in quantum compilation~\cite{tket}. By reducing gate count and other metrics, it suppresses hardware noise and improves the fidelity of executable quantum programs~\cite{preskill}. Template matching performs this optimization by replacing matched subcircuits with equivalent templates from a template library~\cite{iten,rahman2014template}. Conventional template-based optimization methods rely on manually designed or predefined circuit identities~\cite{maslov2005toffoli,bravyi2021clifford,avitabile2022template,gao2023template}. Automated tools such as Quartz~\cite{quartz} can generate large sets of formally verified rewrite rules beyond manually designed identities. Intuitively, larger template libraries offer richer optimization opportunities, potentially enabling greater gate count reductions, but they substantially increase the computational cost of template matching. As the library grows, template lookup and exploration consume an increasing fraction of the compilation time budget, limiting practical deployment for large quantum circuits.

\begin{figure}[t]
  \centering
    \includegraphics[width=0.85\columnwidth]{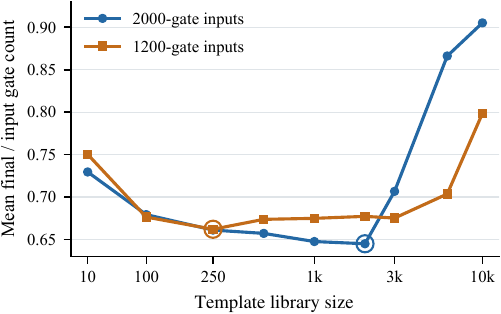}
   \caption{
Impact of library size on optimization results. Each group contains 5 randomly generated circuits. The lowest mean final-to-input gate-count ratios occur at 250 and 2k size for the 1200-gate and 2000-gate groups, respectively.
}
  \label{fig:motivation}
\end{figure}

Simply shrinking the template library reduces matching overhead, but introduces another risk: valuable templates may be discarded, limiting optimization quality.
Moreover, our empirical results in Fig.~\ref{fig:motivation} demonstrate that under a fixed time budget, both excessively small and overly large libraries degrade the final optimization quality, and there exists no universal optimal library size. The best‑performing capacity varies across input circuits, motivating the need to customize both the templates in the library and the library size to each input circuit.

Prior work has made substantial progress in constructing compact and powerful rule sets for quantum circuit rewriting. Quartz~\cite{quartz} builds formally verified equivalence libraries with bounded completeness by enumerating circuit identities. QCEL \cite{qcel} derives a small set of Clifford+T base identities, though deriving complex simplifications from this minimal basis often demands long rewrite chains. QSymb \cite{qsymb} and QUESO \cite{queso} further explore symbolic rules combined with anchoring and beam search, while Quarl \cite{quarl} applies reinforcement learning to select rewrite locations during optimization. Nevertheless, these approaches rely on static libraries or adapt rewriting strategies online; they do not pre-select a circuit-specific library and adjust its size ahead of the template-based final optimization.

To bridge this gap, we propose a two-stage pruning framework to generate circuit-specific template libraries for quantum circuit optimization. The first stage (S1) ranks and selects templates for each input circuit, while the second stage (S2) adaptively determines how many top-ranked templates to retain for the target optimization backend. To our knowledge, this is the first method that prunes a template library for each input circuit before final optimization. The main contributions of this work are summarized as follows:

\begin{enumerate}
\item We formulate template selection as a circuit-specific ranking problem and propose a learning-based ranking
method (S1). By exploiting both global circuit structure and local gate patterns, S1 captures the varying
optimization potential of templates across different circuits. This enables effective library pruning while
preserving the promising optimization opportunities for each input circuit.

\item We propose an adaptive library sizing method (S2) that accounts for the dependence of optimization quality
on both circuit characteristics and search strategies. Using kernel regression, S2 models the relationship
between library size and optimization quality for each search backend. This allows the optimizer to balance
matching overhead against rewrite opportunities under a fixed time budget.

\item We conduct extensive experiments on 26 benchmark circuits and additional large-scale quantum circuits.
Our framework reduces the template library size by more than 99\% on average and achieves mean
gate-removal ratios of $13.43\times$, $6.80\times$, $9.12\times$, and $5.15\times$ relative to Quartz,
QUESO, QCEL+Quartz, and QCEL+QUESO, respectively. Furthermore, it achieves end-to-end speedups of
$7.12\times$--$8.23\times$ in reaching the same optimization quality.
\end{enumerate}

The remainder of this paper is organized as follows.
Section~\ref{sec:background} introduces the background
of quantum circuits and template matching.
Section~\ref{sec:framework} presents an overview of
the proposed two-stage pruning framework.
Section~\ref{s1} describes the first-stage template
pruning method.
Section~\ref{s2} presents the second-stage template
pruning method.
Section~\ref{sec:experiments} presents the experimental
results and analyzes the effectiveness of the two
pruning stages.
Finally, Section~\ref{conclusion} concludes this paper.

\section{Background}
\label{sec:background}
\subsection{Quantum Circuits}
A quantum circuit consists of a sequence of quantum gates
acting on a collection of qubits. A quantum circuit 
$C=(g_1,g_2,\ldots,g_N)$ implements a unitary operator 
$U(C)=U(g_N)\cdots U(g_2)U(g_1)$, where $U(g_i)$ denotes 
the unitary operator of gate $g_i$ on the full quantum system.
This work uses the NAM~\cite{nam} gate set 
$\{H, X, R_z(\theta), \mathrm{CNOT}\}$, a universal gate set 
for quantum computation, where $\theta$ denotes the rotation angle.

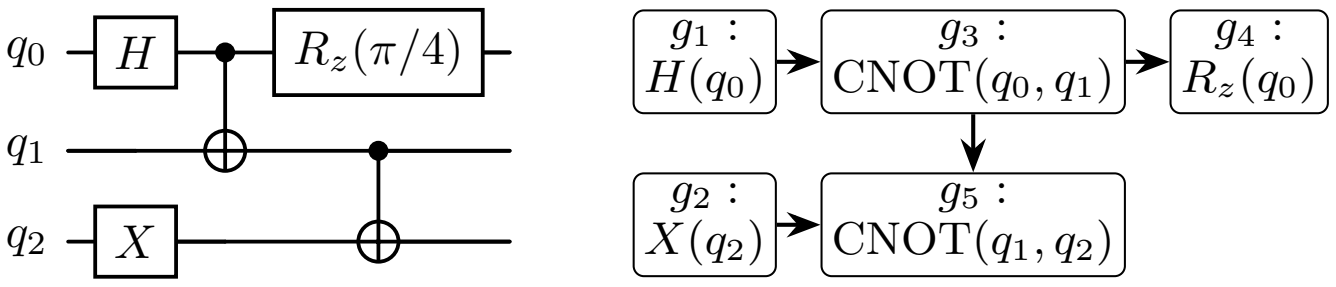
\begin{figure}[t]
\centering
\begin{minipage}[c]{0.4\columnwidth}
  \centering
  \resizebox{\linewidth}{!}{%
    \begin{quantikz}[row sep=2.5mm, column sep=2mm]
      \lstick{$q_0$} & \gate{H} & \ctrl{1} & \gate{R_z(\pi/4)} & \qw \\
      \lstick{$q_1$} & \qw      & \targ{}  & \ctrl{1}          & \qw \\
      \lstick{$q_2$} & \gate{X} & \qw      & \targ{}           & \qw
    \end{quantikz}%
  }%
\end{minipage}\hfill
\begin{minipage}[c]{0.52\columnwidth}
  \centering
  \resizebox{\linewidth}{!}{%
    \begin{tikzpicture}[
      >=Stealth, node distance=4mm and 3mm,
      every node/.style={draw, rounded corners=2pt, align=center,
                         font=\small, inner sep=2pt}
    ]
      \node (g1) {$g_1:$\\$H(q_0)$};
      \node[right=of g1] (g3) {$g_3:$\\$\mathrm{CNOT}(q_0,q_1)$};
      \node[right=of g3] (g4) {$g_4:$\\$R_z(q_0)$};
      \node[below=of g1] (g2) {$g_2:$\\$X(q_2)$};
      \node (g5) at (g3 |- g2) {$g_5:$\\$\mathrm{CNOT}(q_1,q_2)$};

      \path[->, thick]
        (g1) edge (g3)
        (g3) edge (g4)
        (g3) edge (g5)
        (g2) edge (g5);
    \end{tikzpicture}%
  }%
\end{minipage}
\caption{An example quantum circuit and its corresponding directed
acyclic graph (DAG). Each node in the DAG represents a gate, and
each edge represents a dependency relation along a qubit wire.}
\label{fig:qc_dag_example}
\end{figure}

Quantum circuits can be represented as directed acyclic 
graphs (DAGs), where nodes represent quantum gates and 
directed edges capture dependencies between consecutive 
gates along each qubit wire. Fig.~\ref{fig:qc_dag_example} shows an example quantum circuit 
and its corresponding DAG. Such a graph representation makes 
gate dependencies explicit and is convenient for structural 
analysis of circuits.

Quantum circuit optimization aims to reduce resource costs,
such as gate count and circuit depth, while maintaining 
exact equivalence to the original circuit or approximate 
equivalence within a specified error tolerance.
This work focuses on gate count reduction through the 
replacement of local gate sequences with equivalent 
sequences containing fewer gates.

\subsection{Template Matching}
\begin{figure}[t]
\centering
\includegraphics[width=0.48\textwidth]{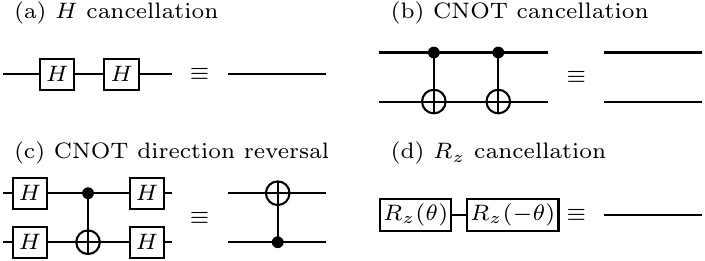}
\caption{Examples of equivalent circuit templates: (a) Hadamard cancellation, (b) CNOT cancellation,  (c) CNOT direction reversal using Hadamard gates, (d) $R_z$ cancellation.}
\label{fig:template_examples}
\end{figure}

A template is a pair of equivalent circuit fragments, $r=(L,R)$, satisfying $U(L) = e^{i\phi}U(R)$ for $\phi \in \mathbb{R}$, where $U(\cdot)$ denotes the unitary operator of the corresponding circuit and $\phi$ is a global phase. When a subcircuit matches $L$, it can be replaced by $R$ without changing the equivalence of the circuit~\cite{maslov}. Templates are also commonly called rewrite rules. Fig.~\ref{fig:template_examples} shows four templates, from gate cancellation to a two‑qubit rewrite.

A template library $\mathcal{L}=\{r_1,\ldots,r_M\}$ collects these templates for one gate set. Automated tools such as Quartz can generate large libraries of formally verified templates, controlled by parameters $n$ and $q$, which represent the maximum number of gates and qubits allowed within each template fragment, respectively.

During optimization, a search backend $E$ matches the templates in $\mathcal{L}$ against a circuit $C$ and explores the resulting candidates. The contents of $\mathcal{L}$ determine which rewrites are available, whereas its size determines how many candidates the search considers. A large library can provide more useful rewrites, but it also raises the search cost. A small library lowers that cost, but it can exclude a transformation that becomes necessary later on.

\section{Framework Overview}
\label{sec:framework}

\begin{figure*}[t]
\centering
\includegraphics[width=0.99\textwidth]{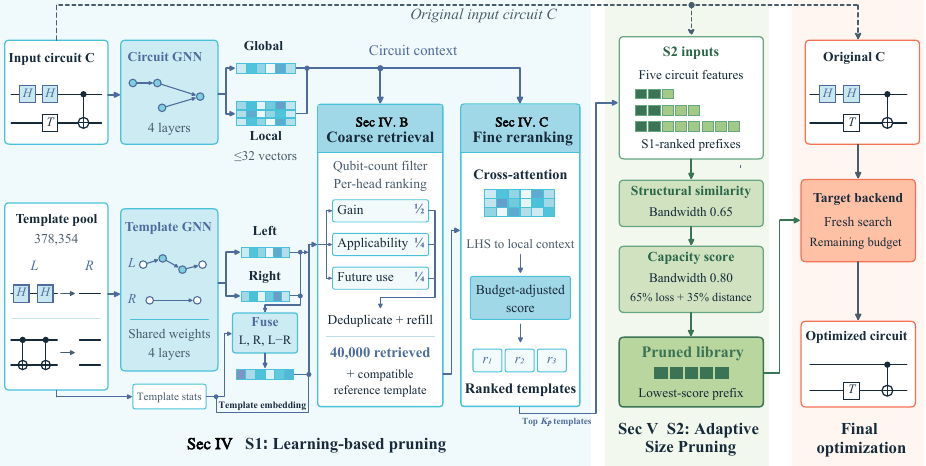}
\caption{Two-stage circuit-specific template pruning. S1 encodes circuits and templates, retrieves candidates, and reranks them to construct a parent library of size $K_p$. S2 uses a backend-specific kernel regression model to determine the library size from circuit features. Final optimization restarts from the original circuit with the pruned template library.}
\label{fig:architecture}
\end{figure*}

Motivated by the trade‑off between optimization quality and matching overhead, we investigate circuit‑specific template pruning, where the template library is tailored individually for each input circuit rather than adopting a universal static set. Our solution proceeds in two successive stages. S1 can be used independently to construct a fixed-size circuit-specific library. In the complete framework, S2 further selects a prefix of the S1 ranked parent library using a backend-specific capacity model.

Fig.~\ref{fig:architecture} illustrates the proposed two-stage framework. 
The initial template library is constructed via Quartz~\cite{quartz}. We first generate two complete template libraries with parameters $(n,q)=(6,4)$ and $(n,q)=(5,3)$, where $n$ and $q$ are the maximum allowed gate count and qubit count within each template fragment. Although these two template libraries contain some overlapping templates, they do not have an inclusion relationship in Quartz. We then merge these two sets and eliminate duplicate items, yielding an full template library of 378,354 templates.
Given an input circuit $C$, in stage S1, we apply learning‑based retrieval and reranking over this library to select $K_p$ templates for circuit $C$. 
Since template rankings alone cannot capture how library size affects search performance, in stage S2, we construct backend-specific capacity models offline using search measurements collected at different library sizes.

The final optimization is then performed on the original
input circuit using the pruned template library for the target backend.

\section{S1: Learning-Based Pruning}
\label{s1}
Given an input circuit $C$ and a template library $\mathcal{L}$, we formulate template selection as a circuit-specific ranking problem. A template may contribute to gate reduction either directly or indirectly by enabling subsequent rewrites. S1 aims to identify and prioritize templates with such optimization potential for each input circuit. To this end, S1 combines graph encoding, multi-task coarse retrieval, and cross-attention-based fine reranking. The top $K_p$ templates are retained to construct a fixed-size parent library for $C$.

\subsection{Graph encoding}
Since the optimization potential of a template depends on both local gate patterns and global circuit structure,
S1 uses graph encoding to capture gate dependencies and provide structural information for template ranking.
We use two separate GNN encoders to produce vector representations for the input circuit and templates.
The Circuit GNN and Template GNN encode the dependency graphs of the input circuit and template sides, respectively. These graphs contain several node types, including gate nodes, input/output boundary nodes, and parameter nodes. The two encoders have separate parameters and use four edge-aware GraphSAGE-style layers~\cite{graphsage}.

\begin{figure}[t]
\centering
\includegraphics[width=0.88\columnwidth]{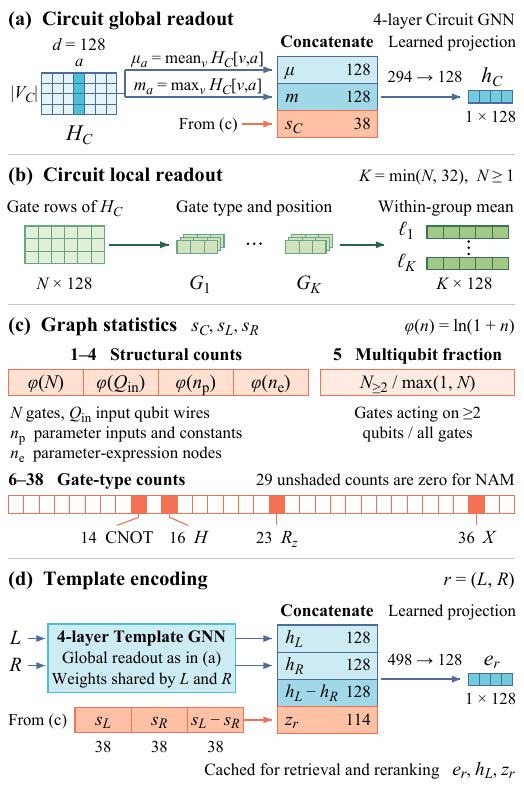}
\caption{Graph encoding for a circuit $C$ and a rewrite template $r=(L,R)$. (a) The global embedding $h_C$ combines pooled node embeddings with circuit statistics. (b) Each local embedding $\ell_k$ averages the gate embeddings in group $G_k$. (c) The statistics vectors $s_C$, $s_L$, and $s_R$ share the same 38 fields. Only the four shaded gate-type counts can be nonzero under NAM. (d) A separate Template GNN encodes both sides with shared weights. A projection combines their embeddings and statistics into the template embedding $e_r$.}
\label{fig:circuit_readouts}
\end{figure}

Fig.~\ref{fig:circuit_readouts} shows the representations of the circuit $C$ and a template $r=(L,R)$. Let $V_C$ be the circuit graph's node set. The Circuit GNN produces a matrix $H_C\in\mathbb{R}^{|V_C|\times d}$ with $d=128$. For each coordinate $a$, we take the mean $\mu_a$ and maximum $m_a$ of $H_C[v,a]$ over $v\in V_C$~\cite{deepsets}. The mean summarizes typical responses, while the maximum preserves strong responses even when few nodes exhibit them. We append 38 statistics $s_C$ to represent circuit size and gate composition explicitly, then project the 294 entries of $[\mu,m,s_C]$ to the global embedding $h_C\in\mathbb{R}^d$.

For the circuit and each template side, the first four entries encode the gate count $N$, the number of input qubit wires $Q_{\mathrm{in}}$, the combined number of parameter inputs and constants $n_{\mathrm{p}}$, and the number of parameter-expression nodes $n_{\mathrm{e}}$. These counts and the 33 gate-type counts use $\varphi(n)=\ln(1+n)$. The fifth entry is $N_{\ge 2}/\max(1,N)$, where $N_{\ge 2}$ counts gates acting on at least two qubits.

Global pooling discards the locations of individual responses. In particular, two large values in different coordinates of $m$ may come from different parts of the circuit. Assessing a potential match requires knowing which features occur together. We retain local context by grouping gate embeddings according to gate type and sequence position. We set $K=\min(N,32)$ to bound the number of local vectors compared with each template.
For circuits with $N>32$ gates, we choose 32 representatives. To cover rare types, we sort gate types by increasing frequency and select the middle occurrence of each type, taking the later of the two central occurrences for an even count. To cover the sequence, we fill the remaining slots from 32 evenly spaced positions rounded to gate indices, skipping duplicates. We form groups $G_1,\ldots,G_K$ by assigning each gate $i$ to the nearest representative $c_k$ under the distance
\begin{equation}
    d(i,c_k)
    = |p_i-p_{c_k}| + \mathbf{1}[t_i \neq t_{c_k}],
    \label{eq:local_pool_distance}
\end{equation}
in which $t_i$ denotes gate type, $N$ is the number of gates, and $p_i = i/(N-1)$ is the normalized sequence position with gate indices starting from zero.
Each local embedding $\ell_k$ is computed as the mean of the node embeddings for all gates assigned to representative $c_k$.
For shorter circuits where $N \le 32$, individual gate embeddings
are used directly.
The resulting global and local embeddings together support the subsequent coarse template retrieval and fine‑grained reranking stages.

The Template GNN uses shared weights to encode both sides
of each template, producing embeddings $h_L$ and $h_R$.
A learned projection maps $[h_L,h_R,h_L-h_R,z_r]$ to
a 128-dimensional template embedding $e_r$, called Rule vector. Here, $z_r$ contains
the structural statistics of both sides and their differences.
Template embeddings are precomputed and cached for
coarse retrieval and fine reranking.

\subsection{Coarse retrieval}
A qubit-count filter is first applied as a pre-pruning step: Any template whose left-hand side contains more qubits than the input circuit is directly discarded. This rule-based filter eliminates some inapplicable templates with negligible computational overhead. Since this filter depends only on qubit counts, it can also be applied before GNN encoding of the input circuit.

Evaluating templates solely by gate reduction may overlook those that enable subsequent optimizations.
To capture both direct and indirect optimization potential, we therefore train three retrieval heads jointly. The gain head ranks candidates by their expected reduction in the final gate count. The initial-applicability head predicts whether a rule matches the original circuit. The future-use head predicts whether it appears on a path to the best circuit found during the search in final optimization. The latter two signals can distinguish candidates even when the gate counts tie.

For the global circuit embedding $h_C$ and local context embeddings $\{\ell_k\}$, each head $j$ assigns template $r$ the score
\begin{equation}
 s_j(C,r)=\frac{e_r^\top W_jh_C+\alpha_j\max_k h_L^\top V_j\ell_k}{\sqrt d}+b_j(z_r),
 \label{eq:s1_coarse}
\end{equation}
where the first term measures global circuit--template relevance, and the second takes the highest relevance score between the
template's left-side embedding $h_L$ and the local context embeddings. The term $b_j(z_r)$ converts template statistics into an additional scalar score, allowing gate counts, qubit counts, and gate composition to influence template ranking. The parameters $W_j$, $V_j$, $\alpha_j$, and $b_j$ are learned independently for the three heads corresponding to
gain, initial applicability, and future use, and $d$ is the embedding dimension.

An initially applicable rule can also be useful without reducing the gate count on its own. Consider the sequence
\begin{equation}
    CX_{c,t}\,X_t\,CX_{c,t} \;\to\; X_t\,CX_{c,t}\,CX_{c,t} \;\to\; X_t .
\end{equation}
Here $CX_{c,t}$ is a CNOT with control $c$ and target $t$, and $X_t$ is a Pauli-$X$ gate on $t$. Commuting $X_t$ past the first CNOT preserves the gate count but allows the two CNOTs to cancel. A filter requiring immediate gain would discard the commutation rule.

Then, the three rankings yield 20,000, 10,000, and 10,000 candidates, respectively. We deduplicate the merged candidate set and refill the candidate templates to 40,000 by alternating the three rankings, then add any omitted compatible rules from the library of $(n,q)=(5,3)$. This preserves candidates that may become useful after intermediate rewrites.

\subsection{Fine reranking}
Coarse retrieval identifies a broad set of promising templates, but its scores may not sufficiently distinguish candidates with similar structural features. To better assess their optimization potential, we use cross-attention and a multi‑layer perceptron to capture template-specific interactions with local circuit structures.
For each candidate template $r=(L,R)$, we use the embedding $h_L$ of its left-hand side as the query and the local circuit embeddings $\ell_k$ as the keys and values in a single cross-attention head~\cite{attention}. 
The attention weight $a_{rk}$ is computed as
\begin{equation}
a_{rk}=\operatorname{softmax}_k\!\left(
\frac{(W_Qh_L)^\top W_K\ell_k}{\sqrt{d}}
\right),
\label{eq:s1_attention}
\end{equation}
where $W_Q$ and $W_K$ are learned projection matrices, and $a_{rk}$ measures the relative relevance of the $k$th local circuit embedding to template $r$.
We then aggregate the local circuit embeddings according to these attention weights to obtain the template-aware circuit context $c_r$ as
\begin{equation}
c_r=\sum_{k=1}^{K}a_{rk}W_V\ell_k,
\label{eq:s1_context}
\end{equation}
where $W_V$ is the learned value projection matrix.

To evaluate each candidate template, we combine the template-aware circuit context $c_r$, the global circuit embedding $h_C$, the template embedding $e_r$, and the interaction terms $h_C\odot e_r$ and $|c_r-e_r|$. Here, $\odot$ denotes element-wise multiplication. We also incorporate template statistics, differences and ratios between the statistics of the template's left-hand side and the input circuit, and the maximum, mean, and standard deviation of the attention logits.
These features are fed into a multilayer perceptron (MLP) with two hidden layers of 256 and 128 units and GELU activations~\cite{gelu}. The MLP output feeds a linear ranking head and two auxiliary linear heads that predict initial applicability and future use, respectively. The ranking score is combined with a learned budget-aware residual calibrated for the target library size $K_p$ to produce the final ranking score. S1 retains the top $K_p$ templates according to this score to construct the circuit-specific parent library.

\subsection{Training}
We adopt supervised learning to train the scoring model of S1.
We construct a labeled dataset of 5,330 circuits sourced from algorithmic generation, structured random generation, inverse rewrite augmentation, and the public RevLib~\cite{revlib} benchmark. The dataset is then split into 4,419 training, 461 validation, and 450 held-out test circuits. The 26 benchmark circuits in Sec.~\ref{sec:experiments} are disjoint from both the training and validation sets.

For each circuit, we randomly sample a batch of candidate templates and run Quartz to generate three kinds of supervision labels.
Gate-reduction labels are ranking pairs that prefer the candidate yielding fewer gates.
Binary initial-applicability labels indicate whether exact matching finds a valid application on the input circuit.
Binary future-use labels mark templates that appeared on any best-found search path as positive.
We typically sample 16 templates. If the first labeling round yields fewer than four valid ranking pairs for a circuit, we resample the same number of candidate templates and perform a second labeling round with a larger search budget.

During backbone training, the coarse gain head and the fine ranking head each minimize the confidence-weighted mean of the pairwise logistic loss $\log(1+\exp(s^- - s^+))$~\cite{ranknet} over the gate-reduction ranking pairs, where $s^+$ and $s^-$ are the scores of the better template and the worse template in one pair, respectively. The initial-applicability and future-use heads in coarse retrieval and fine reranking use class-weighted binary cross-entropy. Each binary loss term has a weight of $0.2$ and is evaluated only on observed labels.

\section{S2: Adaptive Size Pruning}
\label{s2}
Although S1 reduces the template library to a fixed-size parent library, its ranking does not directly indicate which library size yields the best search performance. 
In addition, different search backends explore candidate rewrites in different ways, so the benefit and computational cost of pruning templates may vary across backends.
Therefore, S2 selects how many templates to retain from the S1 ranking before the target backend $E$ starts searching. 

\subsection{Offline capacity modeling}
We use nonparametric kernel regression to score each candidate prefix length $k$ in the S1 ranking. We build models for each backend from the same 50 training circuits drawn from 25 families. None of these circuits is among the benchmark circuits evaluated in Sec.~\ref{sec:experiments}. Each backend $E$ supplies its own gate-count measurements. From these measurements, we construct two curves for each training circuit, one for gate loss and one for distance to the best measured capacities. For a new circuit, the model averages these curves at $k$.

We compute five features from the input circuit before search. Let $N$ be the total gate count, $Q$ the number of qubits acted on by at least one gate, $N_2$ the two-qubit gate count, $N_H$ the Hadamard gate count, and $L$ the logical circuit depth. The Gaussian kernel compares circuits using the vector
\begin{equation}
    \mathbf{x}(C)=\bigl(\log_2 N,\,\log_2 Q,\,N_2/N,\,N_H/N,\,L/N\bigr).
\end{equation}
The log counts describe circuit size and active width on a relative scale. Doubling either count increases its feature by one. The two gate fractions describe which operations are available for local rewrites. In the NAM gate set, $N_2/N$ measures the prevalence of CNOT interactions between wires, and $N_H/N$ measures the prevalence of Hadamard basis changes. The CNOT direction-reversal template in Fig.~\ref{fig:template_examples} involves both gate types. The depth ratio $L/N$ is the reciprocal of the average number of gates per logical layer. At the same gate count, a larger ratio indicates that dependencies force more gates to execute in sequence.

Since evaluating each library capacity is computationally expensive, we limit the measurement budget to ten searches
per training circuit and backend, each with a budget of 60~min. To balance broad coverage of the capacity range
with denser sampling in promising regions, we allocate five measurements to coarse sampling and the remaining
five to adaptive refinement.
To enhance the diversity of the training data without increasing the measurement budget per circuit, we use two coarse grids. We assign each training circuit $C_i$ one of two initial grids $\mathcal{K}_0$, either $\{100,350,1100,2850,6174\}$ or $\{100,550,1700,4100,6174\}$, with 25 circuits per grid.

To identify capacities that may yield lower gate counts, we propose the adaptive refinement procedure in
Algorithm~\ref{alg:s2-offline}. For a given training circuit $C_i$ and backend $E$, let $g(k)=g_{i,E}(k)$ denote the final gate count obtained by $E$ on $C_i$ using the top $k$ templates in the S1 ranking. Given the initial grid $\mathcal{K}_0$ and the five corresponding values of $g(k)$, the algorithm prioritizes intervals with low endpoint gate counts and uses bisection to select five additional capacities, which form $\mathcal{K}_1$.

\begin{algorithm}[!t]
\caption{Offline capacity refinement}
\label{alg:s2-offline}
\KwIn{Initial grid $\mathcal{K}_0$ and final gate counts
$g(k)$ for $k\in\mathcal{K}_0$}
\KwOut{Set $\mathcal{K}_1$ of five additional capacities}
Define $M(u,v)=\operatorname{round}(\sqrt{uv})$\nllabel{ln:s2-mid}\;
Rank intervals $[u,v]$ between consecutive capacities in
$\mathcal{K}_0$ by increasing $\min\{g(u),g(v)\}$.
Break ties by smaller $\max\{g(u),g(v)\}$, then by larger
$\log_2(v/u)$, and finally by smaller $u$\nllabel{ln:s2-rank}\;
Let $[a,b]$ and $[c,d]$ be the two highest-ranked intervals,
in that order\nllabel{ln:s2-best}\;
$m\gets M(a,b)$\nllabel{ln:s2-first}\;
$\mathcal{K}_1\gets\{M(a,m),m,M(m,b)\}$\nllabel{ln:s2-three}\;
$k_{\min}\gets\min\mathcal{K}_0$\nllabel{ln:s2-min}\;
\eIf{$g(k_{\min})=\min_{k\in\mathcal{K}_0}g(k)$}{
    $t\gets\max\{2,\operatorname{round}(k_{\min}/2)\}$\;
    $\mathcal{K}_1\gets\mathcal{K}_1\cup\{t,M(t,k_{\min})\}$\nllabel{ln:s2-below}\;
}{
    $n\gets M(c,d)$\nllabel{ln:s2-second}\;
    $e\gets c$ if $g(c)\leq g(d)$, otherwise $e\gets d$\;
    $\mathcal{K}_1\gets\mathcal{K}_1\cup\{n,M(e,n)\}$\nllabel{ln:s2-near}\;
}
\KwRet{$\mathcal{K}_1$}\;
\end{algorithm}

We split each selected interval $[u,v]$ at its geometric midpoint so that both subintervals represent the same
percentage increase in library size. Line~\ref{ln:s2-mid} rounds this midpoint to the nearest integer, giving
\begin{equation}
    M(u,v)=\operatorname{round}(\sqrt{uv}).
\end{equation}
Lines~\ref{ln:s2-rank}--\ref{ln:s2-best} rank the four intervals by the smaller of the two endpoint gate counts.
Lines~\ref{ln:s2-first}--\ref{ln:s2-three} bisect the top-ranked interval $[a,b]$ and then both halves, yielding three new
capacities. If the smallest initial capacity $k_{\min}$ attains the lowest gate count on the grid, an even smaller library
may perform better. In this case, lines~\ref{ln:s2-min}--\ref{ln:s2-below} explore smaller capacities by halving $k_{\min}$ and computing the geometric midpoint between the resulting capacity and $k_{\min}$. Since $k_{\min}=100$ for both initial grids, the two additional capacities are 50 and 71. Otherwise, lines~\ref{ln:s2-second}--\ref{ln:s2-near} bisect the second-ranked interval $[c,d]$ and then bisect the half adjacent to the endpoint with the lower gate count.

After evaluating the additional capacities in $\mathcal{K}_1$, we could use the smallest capacity that yields the lowest observed gate count as the regression target. However, the same capacity prediction error may lead to substantially different gate losses across circuits.
Elmachtoub and Grigas~\cite{elmachtoub2022smart} address this mismatch by defining loss as the difference between the cost
of the resulting decision and the optimal cost.
Following this principle, S2 uses all measurements from $\mathcal{K}_0\cup\mathcal{K}_1$ to score each candidate
capacity by its relative gate loss and its distance to the nearest observed optimum.

For a fixed backend $E$, let $k_{ij}$ denote the $j$th smallest capacity in $\mathcal{K}_0\cup\mathcal{K}_1$ for
training circuit $C_i$, and let $g_{ij}=g_{i,E}(k_{ij})$ for $j=1,\ldots,10$. We omit the backend index in these
quantities for brevity. The minimum observed gate count is $g_i^*=\min_j g_{ij}$, and the observed gate count range is
$\Delta_i=\max_j g_{ij}-g_i^*$. For $\Delta_i>0$, let $z=\log_2 k$ and $z_{ij}=\log_2 k_{ij}$. We define the normalized gate loss $r_{ij}$  as
\begin{equation}
\begin{aligned}
r_{ij}&=\frac{\log(1+g_{ij}-g_i^*)}
{\log(1+\Delta_i)},
\end{aligned}
\label{eq:capacity_profiles1}
\end{equation}
and the distance $\delta_i(z)$ to the nearest observed optimal capacity as
\begin{equation}
\begin{aligned}
\delta_i(z)&=\min_{j:\,g_{ij}=g_i^*}|z-z_{ij}|.
\end{aligned}
\label{eq:capacity_profiles2}
\end{equation}
The logarithmic transformation reduces the influence of large gate count differences, while normalization maps the
measured losses to $[0,1]$ for comparison across circuits. The distance function accounts for all capacities attaining
the minimum observed gate count.

We linearly interpolate the measured losses $r_{ij}$ in the logarithmic capacity space to obtain a continuous
loss function $r_i(z)$. To reduce the influence of fluctuations at individual measurements and account for
the performance of neighboring capacities, we smooth both $r_i(z)$ and $\delta_i(z)$ using a Gaussian kernel.
The resulting profiles are defined as
\begin{equation}
\begin{aligned}
R_{i,E}(z)&=\int_{-\infty}^{+\infty}
r_i(t)G_h(z-t)\,dt,
\end{aligned}
\label{eq:smoothed_profiles1}
\end{equation}
and
\begin{equation}
\begin{aligned}
D_{i,E}(z)&=\int_{-\infty}^{+\infty}
\delta_i(t)G_h(z-t)\,dt,
\end{aligned}
\label{eq:smoothed_profiles2}
\end{equation}
where $t$ is the integration variable on the $\log_2$ capacity scale, and $G_h(u)=\frac{1}{\sqrt{2\pi}h}
\exp(-u^2/(2h^2))$ is a Gaussian kernel with bandwidth $h=0.80$. 
Beyond the measured range of $z$, both functions are extended with slopes of $-1$ and $0$ at the lower and upper boundaries, respectively.
The smoothed loss $R_{i,E}(z)$ characterizes the relative gate loss around capacity $k$, while the smoothed distance
$D_{i,E}(z)$ measures its proximity to the nearest observed optimum. Together, these profiles guide the online
selection of library capacity.

For each backend $E$, we construct a nonparametric kernel regression model by associating the structural feature vector $\mathbf{x}(C_i)$ of each training circuit with its corresponding capacity profiles $R_{i,E}(z)$ and $D_{i,E}(z)$. 
With the hyperparameters fixed, constructing the model requires no iterative parameter optimization.

\subsection{Online capacity selection}

For an input circuit $C$ and a target backend $E$, S2 uses kernel regression to estimate the score of each candidate
capacity based on the offline profiles $R_{i,E}$ and $D_{i,E}$ of the training circuits. 
Since structurally similar circuits may exhibit similar optimization behavior, we assign greater weights to training circuits that are more similar to $C$. To quantify this similarity, we define the squared structural distance $d_i^2(C)$ between $C$ and each training circuit $C_i$ as
\begin{equation}
d_i^2(C)=\frac{1}{5}\sum_{m=1}^{5}
\left(\frac{x_m(C)-x_m(C_i)}{\sigma_m}\right)^2,
\label{eq:structural_distance}
\end{equation}
where $x_m(C)$ denotes the $m$th component of $\mathbf{x}(C)$ and $\sigma_m$ is the weighted standard deviation of the $m$th feature over the training set.

Based on $d_i^2(C)$, we assign a weight $w_{i,E}(C)$ to the offline profiles $R_{i,E}$ and $D_{i,E}$ of each training
circuit $C_i$. This weight determines how much these profiles contribute to each capacity score for $C$ under backend $E$. We construct the weight $w_{i,E}(C)$ as
\begin{equation}
w_{i,E}(C)\propto\frac{a_{i,E}}{n_i}
\left[0.05+0.95\exp\!\left(-\frac{d_i^2(C)}{2(0.65)^2}\right)\right],
\label{eq:capacity_weights}
\end{equation}
where the weights are normalized over all training circuits so that $\sum_i w_{i,E}(C)=1$. In Eq.\eqref{eq:capacity_weights}, the sensitivity factor $a_{i,E}=\min\{1,\log_2(1+\Delta_i)/3\}$ reduces the weight
of circuits whose gate counts vary little with capacity under backend $E$. 
The factor $1/n_i$ limits the influence of larger families in kernel regression, where $n_i$ denotes the number of
training circuits in the same family as $C_i$.
The Gaussian kernel with bandwidth $0.65$ favors circuits structurally similar to $C$. The offset $0.05$ ensures that less similar circuits still contribute when $a_{i,E}>0$.

To compare candidate capacities, S2 uses the normalized weights $w_{i,E}(C)$ to combine the offline profiles
$R_{i,E}$ and $D_{i,E}$ into a single score $J_E(k\mid C)$. For each $k\in\mathcal{K}=\{2,\ldots,K_p\}$, S2 computes the score as
\begin{equation}
J_E(k\mid C)=\sum_i w_{i,E}(C)
\bigl[0.65R_{i,E}(z)+0.35D_{i,E}(z)\bigr].
\label{eq:capacity_score}
\end{equation}
The larger coefficient on $R_{i,E}$ gives priority to gate
reduction. Finally, S2 selects
\begin{equation}
\hat{k}_E(C)=\min\operatorname*{arg\,min}_{k\in\mathcal{K}}
J_E(k\mid C),
\label{eq:optimal_capacity}
\end{equation}
where $\hat{k}_E(C)$ is the smallest library size that minimizes $J_E(k\mid C)$. S2 retains the highest-ranked templates from the S1 parent library to form a library of size $\hat{k}_E(C)$. Backend $E$ then uses this library to optimize $C$.

\section{Experimental Evaluation}
\label{sec:experiments}

\subsection{Experimental Setup}
We evaluate 26 benchmark circuits sourced from Quartz \cite{quartz} using the NAM gate set $\{H, X, R_z(\theta), \mathrm{CNOT}\}$. All $R_z$ gates in the benchmark circuits have rotation angles of $\pm\pi/4$. These circuits span 5--36 qubits and 45--900 gates, with 8,741 input gates in total. 
All experiments are conducted on a workstation equipped with an Intel Core i9-14900K CPU, an NVIDIA GeForce RTX 5090 GPU, and 64 GB of RAM\footnote{This program will be made publicly available at QuantumQuill platform (\url{https://quantumquill.arclightquantum.com/}).}. 
For the 26 benchmark circuits, we run each method with search seeds 0, 1, and 2 and an end-to-end budget of 60~min per run. To isolate the effect of template library pruning, we disable rotation merging for all methods in the main experiments.

We compare our method against four baselines: Quartz, QUESO, QCEL+Quartz and QCEL+QUESO.

\noindent\textbf{Quartz.}
We employ Quartz’s cost‑based backtracking search for circuit optimization.
The template library we adopt is the aforementioned initial set of 378\,354 directed rewrite rules.

\noindent\textbf{QUESO.}
We adopt the template-matching and maximal beam search optimization components of QUESO \cite{queso}, without invoking its rule synthesis module, using the same 378,354 rewrite rules as Quartz to compare different search strategies.

\noindent\textbf{QCEL+Quartz.} 
QCEL~\cite{qcel} generates a minimal set of rewrite rules for the Clifford+T gate set but does not provide a template‑matching search backend.
We convert QCEL‑generated 302 Clifford+T directed rewrite rules into the NAM gate set.
We then invoke Quartz’s search algorithm to perform template‑matching optimization with these rules, hence the name QCEL+Quartz.

\noindent\textbf{QCEL+QUESO.} 
We use the same 302 directed rewrite rules as in QCEL+Quartz and employ QUESO to perform template-matching optimization.

For our method, we set the size of S1 parent library to $K_p=6,174$ to match that of the Quartz library generated with $(n,q)=(5,3)$. The S2 candidate size set is $\mathcal K=\{2,...,6174\}$. The end-to-end budget includes input-specific scoring, size selection, library export, and final search.

\subsection{Comparison with Baselines}
This section compares our two‑stage pruning framework against four baseline approaches, under a fixed end‑to‑end budget of 60~min per circuit.
Crucially, this total budget includes both the S1 and S2 library‑selection overhead as well as the subsequent final optimization based on template matching.
Table~\ref{tab:quality} summarizes key quantitative metrics, including final gate counts, number of removed gates, selection overhead, and overall speedup across the 26‑circuit benchmark suite.

Across almost all benchmarks, our S1+S2 configuration consistently outperforms the four baselines in gate‑reduction performance.
In terms of win‑tie‑loss (W/T/L) statistics, S1+S2 outperforms Quartz on 25 out of 26 circuits, with no ties and one loss, and achieves perfect wins against QUESO, QCEL+Quartz, and QCEL+QUESO over all test cases.
Compared with Quartz, QUESO, QCEL+Quartz, and QCEL+QUESO, our method achieves mean per-circuit gate-removal ratios of $13.43\times$, $6.80\times$, $9.12\times$, and $5.15\times$, respectively.
When targeting the exact gate‑reduction quality each baseline obtains at 60~min, our approach yields end‑to‑end speedups of $8.11\times$, $8.23\times$, $8.10\times$, and $7.12\times$ over Quartz, QUESO, QCEL+Quartz, and QCEL+QUESO.

\begin{table}[!t]
\centering
\caption{Quality, selection time, and overall speedup under a total budget of 60~\textnormal{min} per circuit.}
\label{tab:quality}
\footnotesize
\setlength{\tabcolsep}{2.5pt}
\renewcommand{\arraystretch}{1.12}
\begin{tabular*}{\columnwidth}{@{\extracolsep{\fill}}lrrrr@{}}
\toprule
Metric & Quartz & QUESO & \shortstack{QCEL+\\Quartz} & \shortstack{QCEL+\\QUESO}\\
\midrule
S1 time (min) & 6.91 & 6.91 & 6.91 & 6.91\\
S2 time (s) & 0.168 & 0.022 & 0.168 & 0.022\\
\addlinespace[2pt]
Initial gates  & 8741 & 8741 & 8741 & 8741\\
Baseline gates & 8,555.33 & 8,524.67 & 8,562.67 & 8,399.67\\
S1+S2 gates & \textbf{7,776} & \textbf{7,224} & \textbf{7,776} & \textbf{7,224}\\
Baseline removed & 185.67 & 216.33 & 178.33 & 341.33\\
S1+S2 removed & 965 & 1,517 & 965 & 1,517\\
\addlinespace[2pt]
Mean removal ratio & $13.43\times$ & $6.80\times$ & $9.12\times$ & $5.15\times$\\
Mean red., baseline & 5.82\% & 5.81\% & 3.33\% & 4.71\%\\
Mean red., S1+S2 & 17.09\% & 21.96\% & 17.09\% & 21.96\%\\
W/T/L & 25/0/1 & 26/0/0 & 26/0/0 & 26/0/0\\
\addlinespace[2pt]
Overall speedup & $8.11\times$ & $8.23\times$ & $8.10\times$ & $7.12\times$\\
\bottomrule
\end{tabular*}
\par\vspace{3pt}
\begin{minipage}{\columnwidth}
\footnotesize
Gate counts average three seed-wise totals over 26 circuits for all four baselines and S1+S2. Removed equals $8,741-\mathrm{Gates}$. S1 and S2 times are circuit means, and each run is truncated using its own time budget. Baselines use 378,354, 378,354, 302, and 302 rules, respectively. Mean red. averages the removed fraction over all 26 inputs. For mean removal ratio, we divide S1+S2’s three-seed mean gate reduction by the baseline’s for each circuit, and average these ratios over circuits, respectively. W/T/L counts wins, ties, and losses in per-circuit mean final counts. Overall speedup divides the baseline's first-hit time by ours at the baseline's final total gate count after 60~min. Both times use summed curves over all 26 circuits, and ours includes S1 and S2.
\end{minipage}
\end{table}

\begin{figure}[!t]
    \centering
    \includegraphics[width=0.5\textwidth]{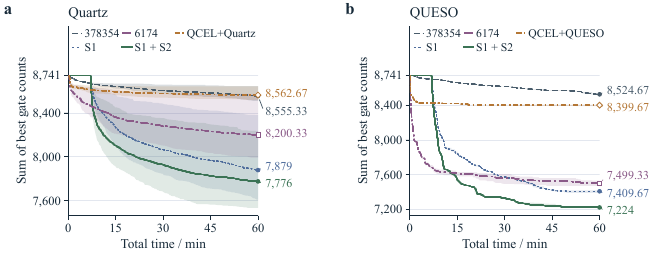}
    \caption{Aggregate gate-count trajectories over 26 circuits within a total budget of 60~min. Panel a shows Quartz with 378,354 and 6174 rules, QCEL+Quartz with 302 rules, and the pruned libraries using Quartz search. Panel b uses QUESO with 378,354 and 6174 rules and QCEL+QUESO with 302 rules. S1 includes its pruning time; S1+S2 includes both stages. Curves show means of three seed-wise sums with observed minimum-to-maximum shading. Due to the low volatility of QUESO, its shadow is not pronounced.}
    \label{fig:ablation_convergence}
\end{figure}

Fig.~\ref{fig:ablation_convergence} plots aggregate gate-count trajectories over time across all 26 circuits for S1, S1+S2, and the Quartz, QUESO, QCEL+Quartz, and QCEL+QUESO baselines.
To evaluate the overall effectiveness of template library pruning, both the Quartz and QUESO baselines use the full template library of 378,354 directed rewrite rules.
We also evaluate both methods using the original Quartz library of 6,174 rules generated with $(n,q)=(5,3)$, which matches the size of the parent library and allows us to isolate the effect of circuit-specific template selection.
The trajectories demonstrate that S1+S2 not only reaches a better final aggregate gate count under the same budget of 60~min, but also arrives at each baseline’s best‑achieved gate count much earlier.
For instance, the full Quartz baseline reaches its final aggregate gate count of 8\,555.33 at 59.73~min and stays at that count through 60~min.
By contrast, our method hits this same gate‑count target at only 7.37~min, which already incorporates the time consumed by S1 and S2.
Similar improvements are observed for QUESO, QCEL+Quartz, and QCEL+QUESO.
To examine the effect of circuit-specific template selection independently of library size, we compare S1 with the original Quartz library containing 6,174 templates. At the same library size, S1 reduces the mean final aggregate gate count. These results demonstrate the benefit of selecting templates according to the structural characteristics of each input circuit in S1.

\begin{figure}[!t]
    \centering
    \includegraphics[width=0.48\textwidth]{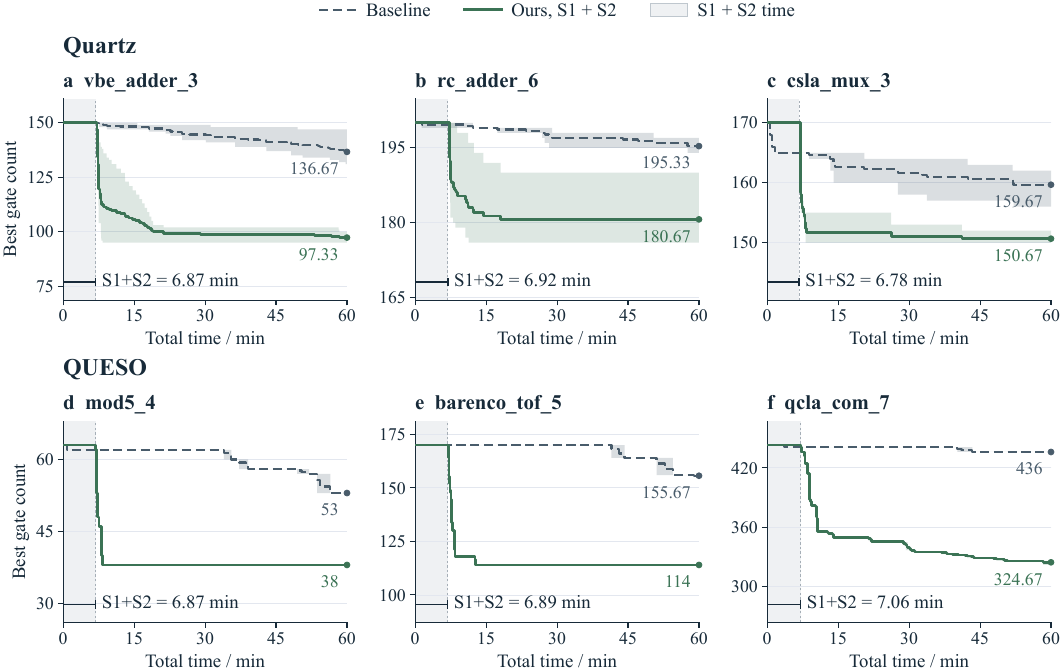}
    \caption{Gate-count trajectories for six distinct favorable cases from the 26-circuit benchmark. Panels a--c compare against Quartz and panels d--f against QUESO. Gray regions mark S1+S2, during which the gate count remains at its input value. }
    \label{fig:selected_circuit_convergence}
\end{figure}

We further examine representative per‑circuit behavior in Fig.~\ref{fig:selected_circuit_convergence} with six favorable test cases.
The gray shaded region denotes wall‑clock time consumed by S1 and S2. No final optimization search runs during this phase, so the gate count stays at its initial value.
Take \texttt{vbe\_adder\_3} as an example. After the full end‑to‑end execution of S1+S2, our framework produces 97.33 gates on average, which compares favorably against Quartz’s 136.67‑gate final result.
Not only does our method achieve superior final optimization quality, it also hits Quartz’s 136.67-gate level much earlier. Even with S1 and S2 library‑selection overhead factored in, this target is reached in merely 7.30~min. Similar trends hold across the other five displayed circuits. 

In summary, within an end‑to‑end budget of 60~min including library‑selection overhead, our two‑stage pruning outperforms all four baselines in both gate‑reduction quality and convergence speed.

\subsection{Analysis of the Two-Stage Pruning}

\begin{figure}[t]
    \centering
    \includegraphics[width=0.85\linewidth]{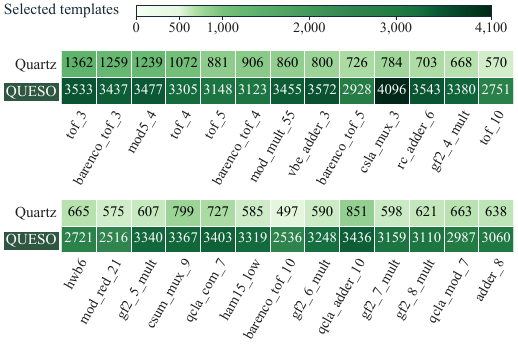}
    \caption{Template library sizes selected by S2 for each input circuit and search backend.}
    \label{fig:selected_capacity}
\end{figure}

Our pruning pipeline consists of two successive stages.
The first stage, S1, drastically shrinks the full template library from 378\,354 to 6\,174 templates, yielding a 98.37\% reduction. 
The second stage, S2, tailors the final library size individually for each circuit and search backend.
After S2 selection, the pruned libraries contain on average 778.69 templates for Quartz and 3\,228.85 for QUESO, corresponding to a further reduction of 87.39\% and 47.70\%. Relative to the full template library of 378\,354 templates, both achieve an overall reduction of more than 99\%.
Fig.~\ref{fig:selected_capacity} visualizes the final library sizes chosen by S2 across all configurations, which demonstrate that our pruning adapts library size to each circuit and backend, rather than adopting a fixed library size for all search tasks.

\begin{figure}[t]
    \centering
    \includegraphics[width=0.99\linewidth]{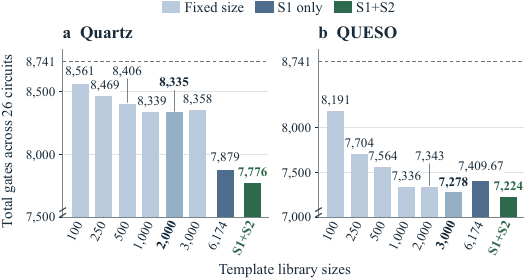}
    \caption{Comparison of fixed and adaptive template library sizes across Quartz and QUESO. In each panel, the first six bars report results for seed 0 only. Results for S1 alone and S1+S2 are averaged over seeds 0, 1, and 2.}
    \label{fig:fixed_capacity}
\end{figure}

To further evaluate the benefit of adaptive library sizing of S2, we compare S1+S2 against several fixed-size configurations using the same S1-ranked templates. As shown in Fig.~\ref{fig:fixed_capacity}, the best fixed size from 100 to 3,000 differs across backends: 2,000 templates for Quartz and 3,000 for QUESO, respectively. In comparison, S1+S2  outperforms all tested fixed-size configurations. These results demonstrate the advantage of backend-aware size selection over a fixed template library size.

\begin{figure}[!t]
    \centering
    \includegraphics[width=0.45\textwidth,]{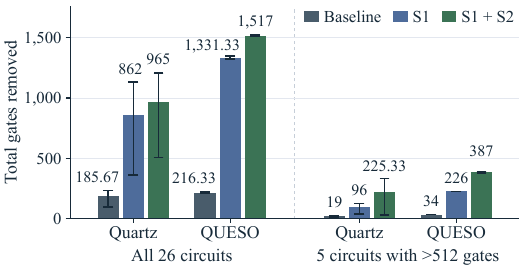}
    \caption{Total gates removed on all 26 benchmark circuits and on the five largest circuits. Bars show the mean across three random seeds.}
    \label{fig:stage_ablation}
\end{figure}

To quantify the individual contribution of each pruning stage, we perform an ablation study under a fixed end‑to‑end budget of 60~min, as summarized in Fig.~\ref{fig:stage_ablation}.
Our evaluation considers three configurations: the unmodified full template‑library baseline, S1‑only pruning, and the complete S1+S2 pipeline.

As shown in Fig.~\ref{fig:stage_ablation}, S1 and S2 substantially boost optimization performance, raising total removed gates from 185.67 to 862 for Quartz and from 216.33 to 1\,331.33 for QUESO in S1.
For Quartz, S2 further increases total gate removal to 965, a gain of 103 gates or 11.95\% compared with S1‑only.
For QUESO, S2 further increases the total number of removed gates to 1\,517, corresponding to an improvement of 185.67 gates or 13.95\% over S1‑only. 
These additional gains can be attributed to S2's adaptive selection of library sizes based on offline backend-specific performance profiles, achieving a better balance between template matching overhead and rewrite opportunities than the fixed-size library in S1.

To evaluate the effectiveness of our method on large circuits, we first consider the five largest circuits in our benchmark, each containing more than 512 input gates.
On this subset, S1+S2 improves the total gate reduction over S1 alone from 96 to 225.33 for Quartz and from 226 to 387 for QUESO.
These gains persist even after accounting for the time overhead of both pruning steps within the total budget of 60~min, demonstrating the potential advantages of S2 on large circuits.

\begin{figure}[t]
    \centering
    \includegraphics[width=0.5\textwidth]{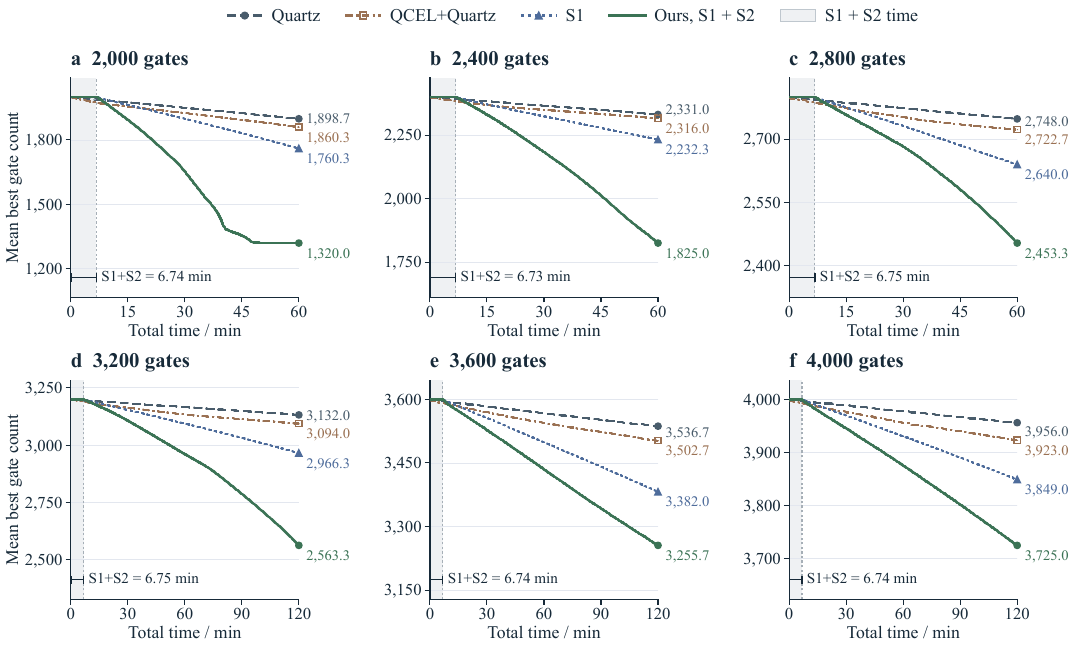}
    \caption{Mean best gate counts for Quartz, QCEL, S1, and S1+S2 on random circuits with 2,000--4,000 input gates. All four methods have an end-to-end budget of 60~min in panels a--c and 120~min in panels d--f. Both proposed variants use Quartz search. }
    \label{fig:quartz-qcel-random-top3-total60}
\end{figure}

To further investigate the effectiveness of S2 on even larger circuits, we conduct additional experiments on randomly generated circuits with 2\,000--4\,000 gates.
The circuit generator independently samples the four NAM gate types $H$, $X$, $R_z$, and $\mathrm{CNOT}$, each with a probability of $25\%$.
Fig.~\ref{fig:quartz-qcel-random-top3-total60} plots six circuit-size groups; each curve averages results over three circuits within the corresponding group.
Using Quartz as the search backend, S1+S2 achieves lower final mean gate counts than S1 alone in all six displayed groups. As the search progresses, the gap in mean gate count generally widens in favor of S1+S2.
These results demonstrate the benefit of S2 pruning on the larger circuits.

\subsection{Extended Experiments}
\label{sec:rm-zx}

A rewrite can create matches for templates that were initially inapplicable. Taking Quartz as an example, we test whether updating the library during final optimization reduces the final gate count. To isolate the effect of update timing, we fix the capacity at 6174 and use S1 ranking without S2. The total budget of 60~min includes all ranking time.

Table~\ref{tab:library-updates} compares a fixed library with three update schedules. The first two schedules check search progress every 10~min and once at 30~min, respectively.
The adaptive schedule determines when to update the library based on the recent search progress.
Specifically, it maintains a sliding window of 5~min and compares the current best gate count
with that obtained 5~min earlier.
As the search proceeds, the window advances to capture the latest improvement in gate count.
For all three update schedules, if the gate count decreases by at most $1\%$ within the preceding
5~min, S1 reranks the templates for the best circuit found so far.
Quartz restarts from this circuit only if the ordered template library changes.
Otherwise, the current search queue is retained. Across the three random seeds, the adaptive schedule achieves a mean total gate count of 7,813, the lowest among the four schedules.

\begin{table}[!t]
\centering
\caption{Quartz gate counts under four library update schedules}
\label{tab:library-updates}
\footnotesize
\setlength{\tabcolsep}{2.5pt}
\renewcommand{\arraystretch}{1.12}
\begin{tabular*}{\columnwidth}{@{\extracolsep{\fill}}lrrrr@{}}
\toprule
Schedule & Seed 0 & Seed 1 & Seed 2 & Mean\\
\midrule
No library updates & 8,380 & 7,610 & 7,647 & 7,879\phantom{.00}\\
Every 10 min & 8,371 & 7,529 & 7,577 & 7,825.67\\
At 30 min & \textbf{8,364} & 7,541 & 7,558 & 7,821\phantom{.00}\\
Adaptive & 8,374 & \textbf{7,509} & \textbf{7,556} & \textbf{7,813}\phantom{.00}\\
\bottomrule
\end{tabular*}
\par\vspace{3pt}
\begin{minipage}{\columnwidth}
\end{minipage}
\end{table}

We return to the S1+S2 libraries selected for the original inputs and apply rotation merging (RM) before the final optimization. Rotation merging is a preprocessing step that combines compatible rotations to reduce the number of $R_z$ gates. As shown in Table~\ref{tab:rm-zx}, enabling RM reduces the final total by 1,241.67 gates for Quartz and 848.67 for QUESO.
QCEL shows that a small set of basic identities suffices to derive all identities within the size bounds. To test whether QCEL provides additional useful rules, we augment the pruned template library with the rules generated by QCEL and compare the two libraries on the same Rotation merging inputs. The results show that on the same Rotation merging inputs, adding QCEL rules to S1+S2 reduces the mean total gate count by a further 55.33 gates with Quartz and 28.67 with QUESO. Both backends also yield lower totals than the QCEL-only baselines in Table~\ref{tab:quality}. 
 
\begin{table}[!t]
\centering
\caption{Effect of RM and QCEL on the mean total gate count over 26 circuits}
\label{tab:rm-zx}
\footnotesize
\setlength{\tabcolsep}{2.5pt}
\renewcommand{\arraystretch}{1.12}
\begin{tabular*}{\columnwidth}{@{\extracolsep{\fill}}lrrr@{}}
\toprule
Backend & S1+S2 & RM+S1+S2 & RM+S1+S2+QCEL\\
\midrule
Quartz & 7,776 & 6,534.33 & 6,479\phantom{.00}\\
QUESO & \textbf{7,224} & \textbf{6,375.33} & \textbf{6,346.67}\\
\bottomrule
\end{tabular*}
\end{table}

\section{Conclusion}
\label{conclusion}
This paper presents a two-stage framework for circuit-specific template library pruning in quantum circuit optimization. By combining learning-based template selection with kernel regression-based library sizing, the framework constructs compact libraries tailored to individual circuits and search backends before optimization. Experiments on 26 benchmark circuits demonstrate that the proposed method substantially reduces library size while achieving lower aggregate final gate counts than Quartz, QUESO, and QCEL. The results also show that pruning improves final optimization convergence, although the benefit after accounting for library selection time varies across search backends. These findings highlight the importance of adapting both template selection and library size to the input circuit and optimization backend.

\section*{Acknowledgment}
The work was supported by the Young Scientists Fund of the Natural Science Foundation of Jiangsu Province (BK20240536) and the National Natural Science Foundation of China (62502203).



\bibliographystyle{IEEEtran}
\bibliography{ref}

\end{document}